\documentclass[pdflatex,sn-mathphys-num]{sn-jnl}

\usepackage{graphicx}%
\usepackage{multirow}%
\usepackage{amsmath,amssymb,amsfonts}%
\usepackage{amsthm}%
\usepackage{mathrsfs}%
\usepackage[title]{appendix}%
\usepackage{xcolor}%
\usepackage{textcomp}%
\usepackage{manyfoot}%
\usepackage{booktabs}%
\usepackage{algorithm}%
\usepackage{algorithmicx}%
\usepackage{algpseudocode}%
\usepackage{listings}%

\usepackage{bm}
\usepackage{lineno}

\usepackage{here}

\usepackage{booktabs}
\usepackage{diagbox}
\usepackage{textcomp}
\usepackage[table]{xcolor}
\usepackage[justification=justified]{caption}

\usepackage{amssymb}
\usepackage{physics} 
\usepackage{array,booktabs,xcolor}
\usepackage{subcaption}

\begin{document}

\title[Article Title]{Efficient cooling design for Er:YAP lasers via thermal modeling}


\author{\fnm{Jigme} \sur{Zangpo}}\email{jigmezangpo11@gmail.com}



\affil{\orgdiv{Sensing and Intellectualizing Technology Unit}, \orgname{National Institute for Fusion Science}, \orgaddress{\street{322-6 Oroshi}, \city{Toki}, \postcode{509-5292}, \state{Gifu}, \country{Japan}}}



\abstract{High-power Er:YAP lasers operating in the 3~$\mu$m spectral region face significant thermal challenges, with approximately 40\% of the pump power dissipated as heat. This heat leads to temperature gradients that induce thermal lensing, mechanical stress, and beam quality degradation—ultimately limiting pump power scalability for applications such as greenhouse gas detection, which demand stable, high-power mid-infrared sources. To address these constraints, we conduct a comprehensive steady-state thermal modeling study of Er:YAP crystals mounted in copper holders, comparing three rod geometries (rectangular, square, and cylindrical) across a range of pump powers (20–45~W), beam radii (180–300~$\mu$m), and crystal dimensions. Our 3D simulations reveal that cylindrical rods exhibit superior thermal performance, reducing the maximum temperature difference ($\Delta T_{\text{max}}$) by 70.7\% compared to prior experimental limits (from 111.38~K at 25~W to 32.64~K at 45~W). Larger beam radii and optimized cross-sections (e.g., 0.25~mm rod radius) further minimize thermal gradients by enhancing heat dissipation. The effectiveness of the cylindrical geometry suggests a potential threefold improvement in power handling, paving the way for more efficient 3~$\mu$m laser systems. This study provides thermally optimized design guidelines that can inform the development of high-performance solid-state lasers for applications such as precision sensing and remote greenhouse gas monitoring.}




\maketitle

\section{Introduction}
\label{intro}
Greenhouse gases (GHGs) contribute significantly to global warming and climate change. Most GHGs, including $\text{CO}_2$ (carbon dioxide), $\text{H}_2\text{O}$ (water vapor), and $\text{N}_2\text{O}$ (nitrous oxide), exhibit strong absorption spectra in the mid-infrared (MIR) region, particularly around 3~$\mu$m\cite{ghgSpectrum}. This makes mid-infrared lasers in this spectral range highly suitable for GHG quantification\cite{mid-infrared1,mid-infrared2}. For long-range remote sensing applications such as LiDAR and DIAL, lasers must combine high output power with exceptional stability.

Recent advances in MIR laser technology have demonstrated promising results. Unlike conventional frequency conversion methods or optical parametric oscillators (OPOs)\cite{opa,opo2,opo1}, linear resonator designs\cite{solid3,solid1,solid2} avoid non-linear crystals, simplifying the cavity architecture\cite{chen20}. For example, Yu et al. employed a linear resonator and achieved an average output power of 8.2~W at 2.92~$\mu$m, though their system required two separate setups and dual pump sources\cite{yu24}. Similarly, Yao et al. generate 6.9~W at the same wavelength\cite{yao20}. However, further power scaling was limited by cavity mode destabilization, despite no observed crystal damage due to the excellent physical properties of Er:YAP and its high laser conversion efficiency. This power saturation arises because the thermal lensing effect, governed by the effective focal length ($f_{th}$), is inversely proportional to the temperature difference ($\Delta T\text{max}$)\cite{uehara2018,uehara19,innocenzi1990deltaT_f}:

\begin{equation}
f_{th}=\frac{\pi k \omega^2}{P_{abs} \left( \frac{dn}{dT} \right)} \left( \frac{1}{1 - e^{-\alpha l}} \right) \propto \frac{1}{\Delta T\text{max}},
\end{equation}
where $k$ is the thermal conductivity ($\text{W}\cdot\text{m}^{-1}\cdot\text{K}^{-1}$), $\omega$ is the beam waist radius ($\text{m}$), $P_{abs}$ is the absorbed power ($\text{W}$), $dn/dT$ is the thermo-optic coefficient ($\text{K}^{-1}$), $\alpha$ is the absorption coefficient ($\text{m}^{-1}$), and $l$ is the crystal length ($\text{m}$).

Higher $\Delta T_\text{max}$ values increase thermal lensing and increase the risk of crystal fracture. 
Ref. \cite{chen20} achieved an optical-to-optical efficiency of approximately 30\%, with nearly 40\% of the pump power converted to heat within the crystal. This accumulation of heat increases $\Delta T_{\text{max}}$, ultimately limiting the pump power to prevent crystal fracture. To address this power saturation, we developed an optimized cooling design for Er:YAP lasers through thermal modeling of the crystal geometry and pump conditions. The $\Delta T_{\text{max}}$ and the tensile stress, $\sigma_{\text{max}}$ can be reduced by either increasing the pump radius or decreasing the crystal diameter. 
In this work, we determine the optimal geometry and pump beam radius to minimize $\Delta T_{\text{max}}$, thereby enabling higher absorbed pump power. In the reference study, thermal lensing limited the use of absorbed power, $P_\text{abs}$, beyond 25~W, at which point the laser output saturated. Our numerical simulations show a 70.69\% reduction in $\Delta T_{\text{max}}$ when $P_\text{abs}$ is increased to 45~W (a 44.4\% increase in absorbed power). Based on the optical-to-optical efficiency reported in the reference, the estimated laser output at this higher $P_\text{abs}$ is approximately 13.5~W, compared to 6.9~W previously.

\section{Theoretical Analysis}
\label{theory}

The temperature distribution in a laser-pumped rod (see Fig. \ref{geometry}) is derived from the Gaussian intensity profile of the pump beam and the steady-state heat equation. The normalized intensity distribution is given by:

\begin{equation}
I(r, z) = \frac{2P_{\text{abs}} \alpha e^{-\alpha z}}{\pi \omega^2(z) (1 - e^{-\alpha l})} \exp\left(-\frac{2r^2}{\omega^2(z)}\right),
\end{equation}
where $\omega(z)$ is the beam radius at axial position $z$, and $r = \sqrt{x^2 + y^2}$ is the radial coordinate in the transverse plane. The corresponding heat density $Q(r,z)$ becomes:

\begin{equation}
Q(r,z) = \xi I(r,z) = \frac{2\xi P_{\text{abs}} \alpha e^{-\alpha z}}{\pi \omega^2(z) (1 - e^{-\alpha l})} \exp\left(-\frac{2r^2}{\omega^2(z)}\right),
\end{equation}
where $\xi$ represents the fractional thermal loading.

The steady-state heat equation in cylindrical coordinates is expressed as:

\begin{equation}
\frac{1}{r}\frac{\partial}{\partial r}\left(r\frac{\partial T}{\partial r}\right) = -\frac{Q(r,z)}{k},
\end{equation}
Multiplying by $r$ and integrating once yields:

\begin{equation}
r\frac{\partial T}{\partial r} = \frac{\xi P_{\text{abs}} \alpha e^{-\alpha z}}{2k \pi (1 - e^{-\alpha l})} \left[\exp\left(-\frac{2r^2}{\omega^2(z)}\right) - 1\right],
\end{equation}
where the integration constant vanishes due to symmetry at $r=0$. Dividing by $r$ and integrating again gives the general solution:

\begin{equation}
T(r,z) = \frac{\xi P_{\text{abs}} \alpha e^{-\alpha z}}{4k \pi (1 - e^{-\alpha l})} \left[\text{Ei}\left(-\frac{2r^2}{\omega^2(z)}\right) - \ln r^2 \right] + C_2,
\end{equation}
where $\text{Ei}(x)$ is the exponential integral.

Applying the boundary condition at the crystal edge $r = r_b$ where $T(r_b,z) = T_0$, we determine the constant $C_2$:

\begin{equation}
C_2 = T_0 - \frac{\xi P_{\text{abs}} \alpha e^{-\alpha z}}{4k \pi (1 - e^{-\alpha l})} \left[\text{Ei}\left(-\frac{2r_b^2}{\omega^2(z)}\right) - \ln r_b^2 \right].
\end{equation}
The temperature difference $\Delta T(r,z) = T(r,z) - T_0$ is then:

\begin{equation}
\Delta T(r,z) = \frac{\xi P_{\text{abs}} \alpha e^{-\alpha z}}{4k \pi (1 - e^{-\alpha l})} \left[\text{Ei}\left(-\frac{2r^2}{\omega^2(z)}\right) - \text{Ei}\left(-\frac{2r_b^2}{\omega^2(z)}\right) - \ln\left(\frac{r^2}{r_b^2}\right) \right].
\end{equation}
The exponential integral term $\text{Ei}\left(-\frac{2r_b^2}{\omega^2(z)}\right)$ typically becomes negligible when $\frac{2r_b^2}{\omega^2(z)} \gg 1$, as it decays rapidly with increasing arguments. In most practical cases, this term is small compared to the logarithmic terms and can be safely omitted from the expression of $\Delta T(r,z)$\cite{innocenzi1990deltaT_f, chen1999design}. For small radii ($r \ll \omega(z)$), we use the series expansion of the exponential integral:

\begin{equation}
\text{Ei}(-x) = \gamma + \ln x + \sum_{n=1}^\infty \frac{(-1)^n x^n}{n \cdot n!},
\end{equation}
where $\gamma \approx 0.5772$ is the Euler-Mascheroni constant. The maximum temperature difference, $\Delta T_{\text{max}}$, occurs at $r=0,z=0$ and is given by:

\begin{equation}
\Delta T_{\text{max}} \approx \frac{\xi P_{\text{abs}} \alpha e^{-\alpha z}}{4k \pi (1 - e^{-\alpha l})} \left[\gamma + \ln\left(\frac{2r_b^2}{\omega^2}\right) \right].
\label{finaldelta}
\end{equation}

Equation \ref{finaldelta} gives the analytical solution for the temperature difference in a cylindrical laser rod. The solution depends on several parameters, but in this case, only $r_b$, $l$, and $\omega$ can be varied, while $\xi$, $k$, and $\alpha$ remain fixed.

\section{Simulation condition}
The geometry of the crystal and the boundary conditions used in the simulation are described in Section \ref{section_geometry}, while the thermal and mechanical properties of the crystal and the copper holder are presented in Section \ref{section_properties}.

\subsection{Geometry and boundary condition}
\label{section_geometry}
\begin{figure}[htp!]
 \centering
 \captionsetup{justification=justified}
\includegraphics[width=.80\linewidth]{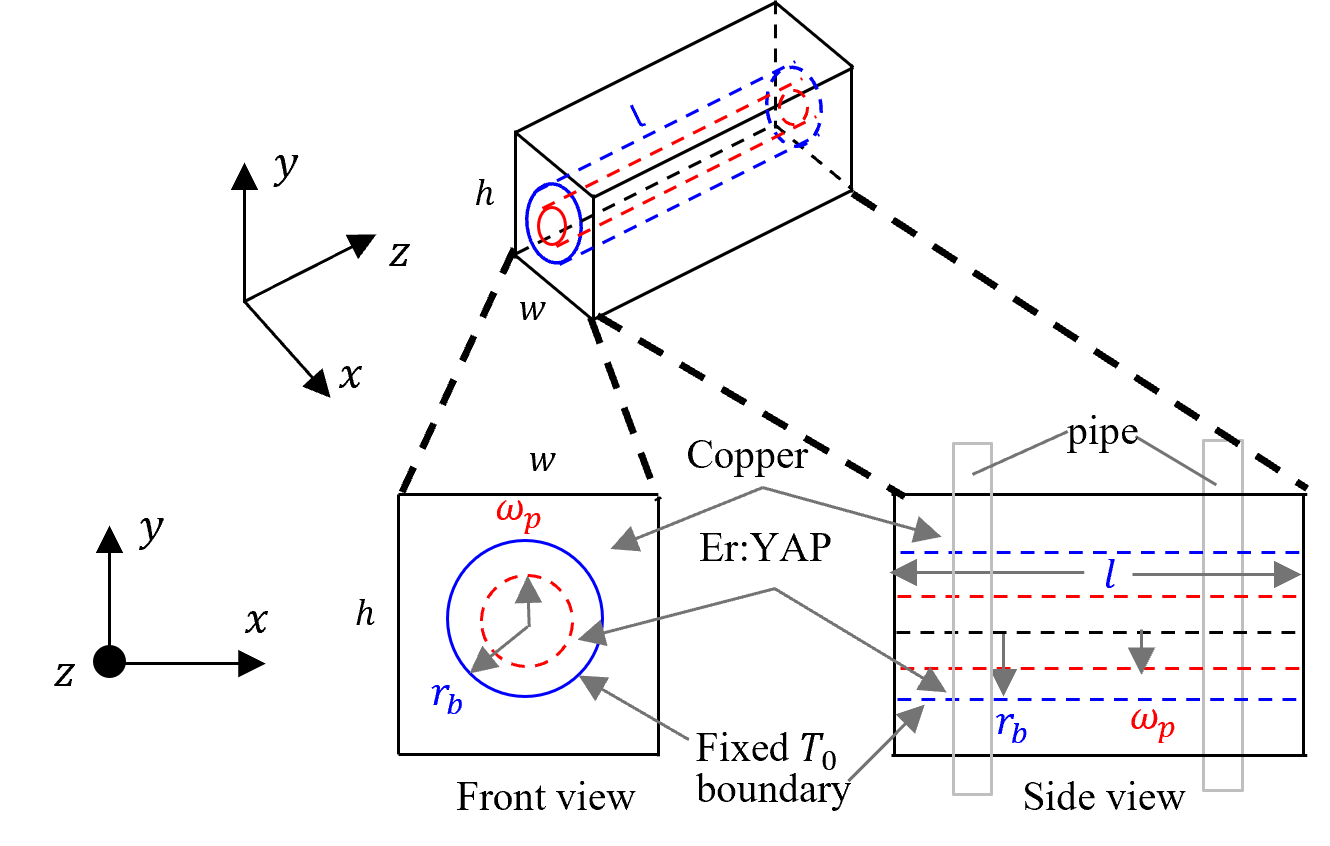}
\caption{3D Geometry configuration showing front and side views of the Er:YAP laser cylindrical rod and copper holder assembly. 
        The holder dimensions are fixed at $15 \times 15~\text{mm}^2$ laterally, with length $l$ equal to the crystal axial length.}
\label{geometry}
\end{figure}

We optimize $\Delta T_\text{max}$ for three classes of 3D Er:YAP crystals: (i) a rectangular rod with variable width $w$, height $w_1$, and length $l$; (ii) a square rod with variable width $w$ (equal to the rectangular rod) and length $l$; and (iii) a cylindrical rod with variable radius $r_b$ and length $l$. All geometric parameters, including cross-sectional dimensions and axial lengths, are independently optimized. The crystals (square and cylindrical rods) are mounted in copper holders with fixed lateral dimensions of $15 \times 15~\text{mm}^2$ and length $l$. For the rectangular rod, the dimension of the copper holder is $15 \times 18 \times l~\text{mm}^3$. The crystal and holder lengths are equal. The thermal domain is modeled by subtracting each crystal's volume from that of its copper holder, and the resulting combined geometry is used for finite-element simulation. Figure~\ref{geometry} illustrates one such geometric configuration (for cylindrical rod with copper holder).

The applied boundary conditions are summarized in Table \ref{tab:boundary_conditions}. The front and rear surfaces of the copper (aligned with the z-axis, corresponding to the pump beam propagation direction) lack water cooling. These surfaces were assigned free convection boundary conditions with air, governed by:

\begin{equation}
k \frac{\partial T}{\partial x} = h_{\text{air}} (T - T_{\text{air}}),
\label{bcair}
\end{equation}
where the left-hand side follows Fourier's Law of heat conduction with $\frac{\partial T}{\partial x}$ being the temperature gradient, while the right-hand side represents Newton's Law of Cooling. Here, $h_{\text{air}}$ (W/m$^2\cdot$K) is the convective heat transfer and $(T - T_{\text{air}})$ denotes the temperature difference between the surface, $T$, and the ambient air, $T_{\text{air}}$.

Similarly, the top and bottom copper faces were modeled with identical free convection conditions (Eq. \ref{bcair}), as they are not in contact with the water cooling system. In contrast, the left and right surfaces of the copper holder ($x = 0$ and $x = W$) feature forced convection boundary conditions to account for water cooling channels:

\begin{equation}
k \frac{\partial T}{\partial x} = h_{\text{fw}} (T - T_{\text{fw}}),
\end{equation}
where $h_{\text{fw}}$ is the heat transfer coefficient of water cooling and $T_{\text{fw}}$ (K) represents the ambient temperature of forced water cooling.

\begin{table}[h]
\centering
\caption{Boundary Conditions for Thermal Modeling}
\label{tab:boundary_conditions}
\arrayrulecolor{red}
\small
\begin{tabular}{@{}>{\centering\arraybackslash}m{2.2cm}
                >{\centering\arraybackslash}m{1.2cm}
                >{\centering\arraybackslash}m{2.8cm}
                >{\centering\arraybackslash}m{5.3cm}@{}}
\toprule
\textbf{Face} & \textbf{Axis} & \textbf{Physical Contact} & \textbf{Boundary Condition} \\ 
\midrule
Front/Back $(z = 0, l)$ & z & Laser input/output, open to air & 
\begin{tabular}[c]{@{}c@{}}
\scriptsize Free convection gases: \\
\scriptsize $\displaystyle -k \cdot \frac{\partial T}{\partial y} = h_{\text{air}}(T - T_{\text{air}})$ \\
\scriptsize $h_{\text{air}} \approx 20\ \text{W}\cdot\text{m}^{-2}\cdot\text{K}^{-1}$~\cite{book_ht} \\
\scriptsize $T_{\text{air}} = 20^\circ\text{C}$
\end{tabular} \\ 
\midrule
Top/Bottom $(y = 0, H)$ & y & Copper holder (no water cooling) & 
\begin{tabular}[c]{@{}c@{}}
\scriptsize Free convection gases: \\
\scriptsize $\displaystyle -k \cdot \frac{\partial T}{\partial y} = h_{\text{air}}(T - T_{\text{air}})$ \\
\scriptsize $h_{\text{air}} \approx 20\ \text{W}\cdot\text{m}^{-2}\cdot\text{K}^{-1}$~\cite{book_ht} \\
\scriptsize $T_{\text{air}} = 20^\circ\text{C}$
\end{tabular} \\
\midrule
Left/Right $(x = 0, W)$ & x & Copper holder with water cooling & 
\begin{tabular}[c]{@{}c@{}}
\scriptsize Forced convection liquids: \\
\scriptsize $\displaystyle -k \cdot \frac{\partial T}{\partial x} = h_{\text{fw}}(T - T_{\text{fw}})$ \\
\scriptsize $h_{\text{fw}} \approx 2\times10^4\ \text{W}\cdot\text{m}^{-2}\cdot\text{K}^{-1}$~\cite{book_ht} \\
\scriptsize $T_{\text{fw}} = 15^\circ\text{C}$~\cite{chiller}
\end{tabular} \\ 
\bottomrule
\end{tabular}
\end{table}

\subsection{Thermal and mechanical properties}
\label{section_properties}
The thermal and mechanical properties of Er:YAP and copper, to simulate heat transfer, are summarized in Tables \ref{tab:ErYAP_Copper_properties}. The Er:YAP properties, including the anisotropic thermal conductivity and expansion coefficients along the crystallographic axes ($a$, $b$, $c$), were adopted from \cite{chen20}. Copper properties, to model the heat dissipation of the holder, were obtained from \cite{Copper}.

\begin{table}[h]
\centering
\caption{Thermal and mechanical properties of Er:YAP crystal and copper}
\label{tab:ErYAP_Copper_properties}
\arrayrulecolor{red}
\begin{tabular}{>{\centering\arraybackslash}m{2.5cm} 
                >{\centering\arraybackslash}m{1.2cm} 
                >{\centering\arraybackslash}m{3.8cm} 
                >{\centering\arraybackslash}m{2cm} 
                >{\centering\arraybackslash}m{1cm}}
\toprule
\textbf{Parameter} & \textbf{Variable} & \textbf{Value(Er:YAP)} & \textbf{Value(Copper)} & \textbf{Unit} \\ 
\midrule
Thermal Conductivity & $k$ & 11.6 ($\parallel a$), 9.9 ($\parallel b$), 12.3 ($\parallel c$) & 400 & W/m·K \\ 
\midrule
Density & $\rho$ & 5350 & 8930 & kg/m\textsuperscript{3} \\ 
\midrule
Heat Capacity & $C_p$ & 557 & 385 & J/kg·K \\ 
\midrule
Thermal Expansion & $\alpha_T$ & 9.18 ($\parallel a$), 1.49 ($\parallel b$), 7.61 ($\parallel c$) & 17 & 10\textsuperscript{-6} K\textsuperscript{-1} \\ 
\midrule
Young's Modulus & $E$ & 220 & 110 & GPa \\ 
\midrule
Poisson's Ratio & $\nu$ & 0.30 & 0.343 & - \\ 
\midrule
Absorption coefficient & $\alpha$ & 115 & - & m\textsuperscript{3} \\
\midrule
Fractional thermal loading & $\xi$ & 0.70 & - & - \\
\bottomrule
\end{tabular}
\end{table}


\section{Simulation results}
\label{simulation}
We prepared three geometric configurations (discussed in Section~\ref{section_geometry}) to analyze heat transfer. All configurations share the same length ($l$ mm) but differ in cross-section: $w \times w_1$~mm$^2$ rectangular, $w \times w$~mm$^2$ square, and cylindrical rod with radius $r_b$~ mm. The thermal domain is constructed by first subtracting the geometry of the crystal from a copper block with fixed dimensions of $15 \times 15 \times l~\text{mm}^3$ for square and cylindrical rods, and $15 \times 18 \times l~\text{mm}^3$ for rectangular rod, resulting in a hollowed holder. The actual crystal is then reinserted into this hollow space and the two parts are united to form a final geometry. The resulting geometry is used for finite-element heat transfer analysis.

Since the analytical solution (Eq.~\ref{finaldelta}) is derived for a 2D cylindrical rod, we first performed 2D simulations of the cylindrical rod to compare with analytical results under same conditions to Yao et al. \cite{yao20}. While obtaining exact analytical solutions for Er:YAP's anisotropic properties is challenging, we neglected this anisotropy due to similar thermal properties along the \textit{a}- and \textit{c}-axes. For simulation validation, we used a beam radius of $\omega = 186~\mu$m and absorbed power $P_{\text{abs}} = 25$~W, with other parameters from Table~\ref{tab:ErYAP_Copper_properties} and boundary conditions from Table~\ref{tab:boundary_conditions}. The thermal conductivity and expansion coefficients of Er:YAP were selected along the \textit{a}-axis \cite{yao20,dong2010growth} for comparison with analytical and 2D simulation results. The analytical $\Delta T_{\text{max}}$ was 106.45~K, while the 2D simulation yielded 106.85~K, showing excellent agreement with only 0.38\% error.

As demonstrated in Fig. 2 of \cite{yao20}, the output laser saturates beyond 25 W of absorbed power. For the 3D cylindrical rod under \cite{yao20}'s conditions, the simulated $\Delta T_{\text{max}}$ was 111.38 K. Although the theoretical limit for $\Delta T_{\text{max}}$ approaches 350 K \cite{limit}, Yao et al. experimentally determined 25 W as the maximum pump power. Our thermal management strategy therefore aims to maintain $\Delta T_{\text{max}}$ below 111.38 K.

To optimize $\Delta T_{\text{max}}$, since $\Delta T_{\text{max}} \propto \ln\left(\frac{2r_b^2}{\omega}\right)$, the simulation requires $\frac{2r_b^2}{\omega} > 1 \implies r_b > \frac{\omega}{\sqrt{2}} = 0.707\omega$. For the largest $\omega = 300,\mu\text{m}$, $r_b$ must be at least $0.212,\text{mm}$; we considered starting with $r_b = 0.25,\text{mm}$. For rectangular and square rods, the starting width is $w = 0.5$ mm.

\subsection{Rectangular crystal rod}
\label{rectrod}

\begin{figure}[htp!]
 \centering
 \captionsetup{justification=justified}
\includegraphics[width=\linewidth]{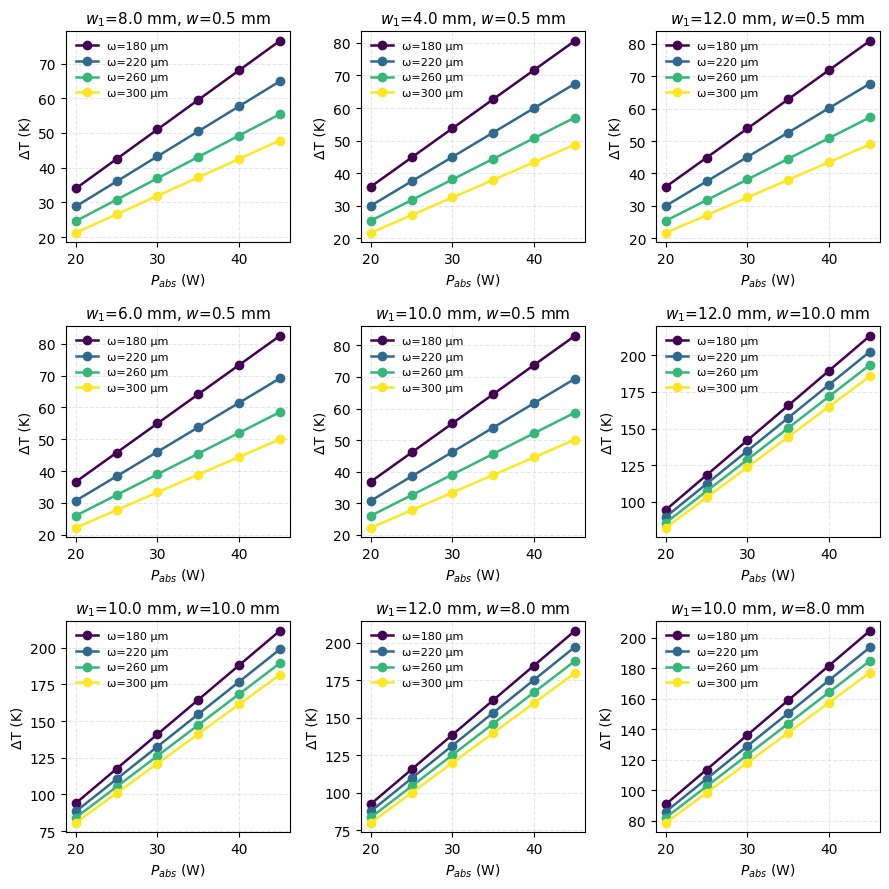}
\caption{$\Delta T_{\text{max}}$ against $P_\text{abs}$ for different width $w$ and $w_1$ of rectangular laser rod.}
\label{RectdeltaVsPabs}
\end{figure}

Our simulation results in Fig.~\ref{RectdeltaVsPabs} show the variation of $\Delta T_{\text{max}}$ with $P_{\text{abs}}$ for rectangular laser rods. In this analysis, we vary the cross-sectional dimensions $w$ (shorter side) and $w_1$ (longer side). Here,the length of crystal is 20 mm.

In Fig.~\ref{RectdeltaVsPabs}, $P_{\text{abs}}$ is varied from 20 W to 45 W, and each subplot represents a different rectangular configuration. Beam radii $\omega = {180, 220, 260, 300}$~$\mu$m are tested, where each curve corresponds to a fixed $\omega$ and shows $\Delta T_{\text{max}}$'s dependence on $P_{\text{abs}}$. To optimize computational resources, simulations begin at $P_{\text{abs}} = 20$ W, omitting lower values based on Yao et al.'s experimental demonstration of safe operation at 25 W. The $P_{\text{abs}} \in [20, 45]$ W. 

Fig.~\ref{RectdeltaVsPabs} selectively presents the rectangular configurations producing the 5 lowest  and 4 highest $\Delta T_{\text{max}}$ values for the combination between $w \in [0.5, 10]$ mm and $w_1 \in [4, 12]$ mm. 

As expected, $\Delta T_{\text{max}}$ increases linearly with absorbed power since $\Delta T_{\text{max}} \propto P_{\text{abs}}$ under steady-state thermal conditions. We are interested in higher $P_\text{abs}$ levels to maximize laser output. At $P_{\text{abs}} = 45$~W, the most effective cooling was achieved using narrow cross-sections with minimal width $w = 0.5$~mm. Specifically, the configuration $w \times w_1 = 0.5 \times 8$~mm$^2$ yielded the lowest $\Delta T_{\text{max}} = 47.81$~K when combined with a beam radius $\omega = 300~\mu$m. Similar performance was observed for $0.5 \times 4$~mm$^2$ ($\Delta T_{\text{max}} = 48.73$~K), $0.5 \times 12$~mm$^2$ ($48.93$~K), and $0.5 \times 6$~mm$^2$ ($49.98$~K), demonstrating that reducing $w$ to low will give a thermal management benefits while the longer dimension $w_1$ shows relatively minor influence within this parameter space. 

Conversely, symmetric large cross-sections exhibited markedly poorer performance. The worst-case scenarios occurred with $10 \times 12$~mm$^2$ and $10 \times 10$~mm$^2$ configurations, producing $\Delta T_{\text{max}}$ values of $213.05$~K and $211.48$~K respectively when using smaller beam radii ($\omega = 180~\mu$m). In increase of 4 times in thermal gradient compared to the optimal narrow designs, emphasizing the critical importance of both geometric optimization and beam parameter selection.

\subsection{Square crystal rod}
\label{squarerod}

\begin{figure}[htp!]
 \centering
 \captionsetup{justification=justified}
\includegraphics[width=\linewidth]{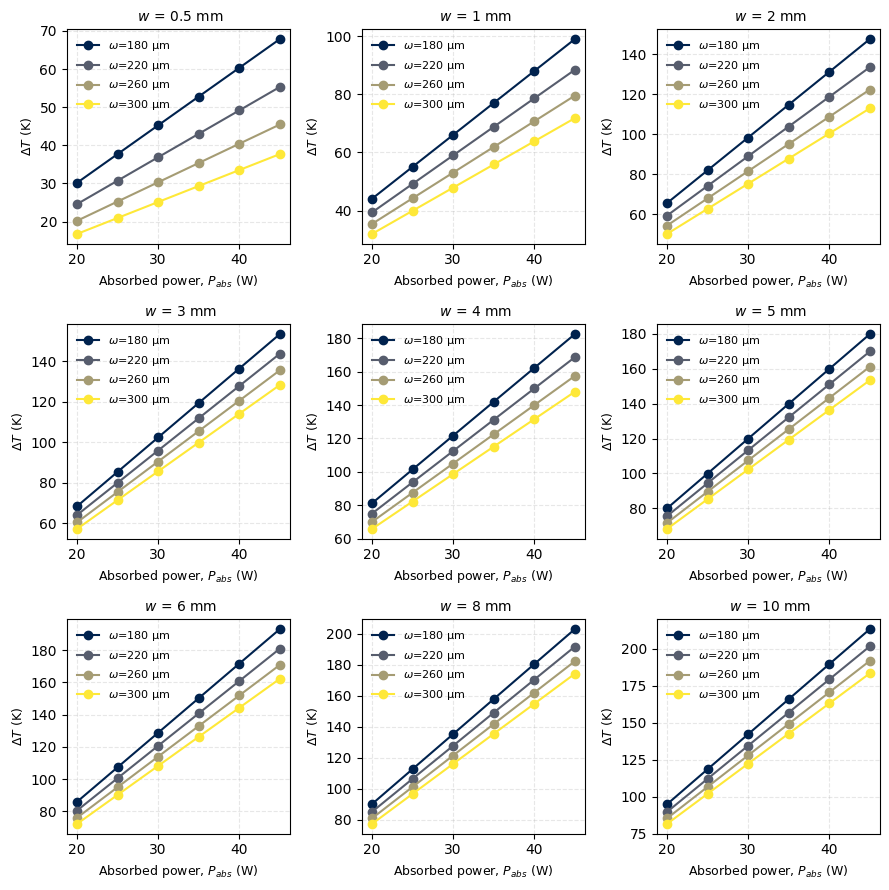}
\caption{$\Delta T_{\text{max}}$ against $P_\text{abs}$ for different $w$ of square laser rod.}
\label{SquaredeltaVsPabs}
\end{figure}

Similarly, we simulated square laser rods to analyze their thermal performance. Figure~\ref{SquaredeltaVsPabs} shows the relationship between $\Delta T_{\text{max}}$ and $P_{\text{abs}}$ for square rods with widths $w \in [0.5, 10]$ mm. Each subplot represents a square cross-section with equal transverse dimensions, where individual curves correspond to fixed $\omega$ values.

Following the rectangular rod methodology, we examined for the same $P_{\text{abs}}$ and beam radii. The results demonstrate two clear thermal trends: increasing the beam radius $\omega$ from 180~\textmu m to 300~\textmu m for the fixed width $w$ reduces $\Delta T_{\text{max}}$ and also increasing the rod width $w$ from 0.5~mm to 10~mm at fixed $\omega$ decreases $\Delta T_{\text{max}}$.

At $P_{\text{abs}} = 45$~W, the $w = 10$~mm and $\omega = 180$~\textmu m combination yields $\Delta T_{\text{max}}=213.35$~K, indicating significant heat concentration. In contrast, the optimal configuration ($w = 0.5$~mm, $\omega = 300$~\textmu m) achieves $\Delta T_{\text{max}} = 37.70$~K – a 21.14\% reduction compared to the rectangular rod ($0.5 \times 8$ mm$^2$) under the same conditions.  

These square rod results establish essential baseline data for rectangular rod comparisons at equivalent widths, confirming that both larger beam radii and cross-sections effectively mitigate thermal loading.

\subsection{Cylindrical crystal rod}
\label{cynrod}

\begin{figure}[htp!]
 \centering
 \captionsetup{justification=justified}
\includegraphics[width=\linewidth]{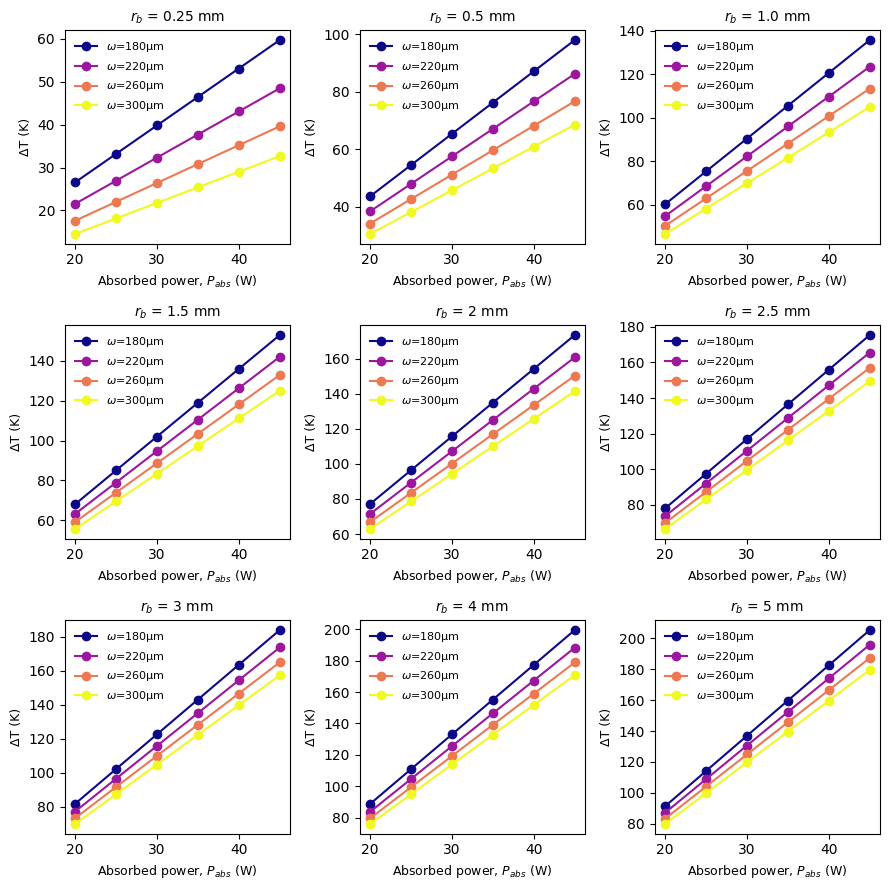}
\caption{$\Delta T_{\text{max}}$ against $P_\text{abs}$ for different beam radius at fixed radius of cylindrical crystal rod.}
\label{CyndeltaVsPabs}
\end{figure}

The final geometry we used to determine the optimized $\Delta T_\text{max}$ is a cylindrical rod. Figure~\ref{CyndeltaVsPabs} shows the variation of the maximum temperature rise ($\Delta T_{\text{max}}$) with absorbed power ($P_{\text{abs}}$) for cylindrical laser rods of varying radius $r_b$. Each subplot corresponds to a different cylinder radius $r_b$ ranging from 0.25 mm to 5 mm. For each configuration, simulations were performed under the same conditions as the rectangular rod, i.e., the same $P_\text{abs}$ and radii.

Similar to the square rod, $\Delta T_\text{max}$ decreases when $r_b$ is reduced at fixed $\omega$ and when $\omega$ is increased at fixed $r_b$.
At $r_b = 0.25$ mm, $P_{\text{abs}} = 45$ W, and $\omega = 300,\mu$m, the $\Delta T_{\text{max}}$ is 32.64 K, which represents a reduction of 13.42\% and 31.73\% compared to the square and rectangular rod under the same conditions, respectively.

These results confirm that increasing $\omega$ reduces $\Delta T_\text{max}$ by distributing the absorbed power over a wider area. However, larger rod radii $r_b$ can lead to higher $\Delta T_{\text{max}}$, especially near the beam center, due to limited transverse heat conduction in the larger volume. Thus, optimizing both the rod size and beam size is essential for thermal management in cylindrical gain media.

\subsection{Choosing different axis for thermal conductivity}
In the previous results (Sections \ref{rectrod}, \ref{squarerod}, and \ref{cynrod}), we showed the thermal conductivity along the \textit{c}-axis as the propagation direction. In this section, we simulated the thermal performance by changing the thermal conductivity axes (\textit{a} and \textit{b}) along the propagation direction. Since the cylindrical laser rod performs better than the rectangular and square rods, we focus here only on the cylindrical rod. We consider $P_\text{abs}=45$W, $r_b=0.25$mm and $l=20$ mm. 

Table \ref{cases} shows how the thermal conductivity axis orientation can be considered. Three cases were considered, and simulations were performed for each case. Table \ref{tab:thermal_cases} presents the results for all three cases.  

Although the \textit{c}-axis has higher intrinsic thermal conductivity than the \textit{a}-axis, when used as the propagation axis, the \textit{a}-axis performs better than the \textit{c}-axis (32.6 K vs. 30.57 K at $\omega=300~\mu$m, and 59.68 K vs. 55.74 K at $\omega=180~\mu$m). This behavior is likely due to the higher radial thermal conductivity. The radial thermal conductivity was estimated as $k_r = \frac{k_x + k_y}{2}$, where Case 1 has $k_r = 10.75$ and Case 2 has $k_r = 11.1$, which is higher than Case 1. As expected, higher thermal conductivity leads to a lower maximum temperature rise ($\Delta T_\text{max}$). In Case 3, with low thermal conductivity along the propagation direction, $\Delta T_\text{max}$ is higher compared to Cases 1 and 2.

\begin{table}[h!]
\centering
\caption{Thermal conductivity tensors for (a) Case 1, (b) Case 2, and (c) Case 3.}
\label{cases}
\begin{tabular}{ccc}
\begin{minipage}{0.28\textwidth}
\centering
\subcaption*{(a) Case 1}
\begin{tabular}{|c|c|c|}
\hline
11.6 & 0 & 0 \\
\hline
0 & 9.9 & 0 \\
\hline
0 & 0 & 12.3 \\
\hline
\end{tabular}
\end{minipage}
&
\begin{minipage}{0.28\textwidth}
\centering
\subcaption*{(b) Case 2}
\begin{tabular}{|c|c|c|}
\hline
9.9 & 0 & 0 \\
\hline
0 & 12.3 & 0 \\
\hline
0 & 0 & 11.6 \\
\hline
\end{tabular}
\end{minipage}
&
\begin{minipage}{0.28\textwidth}
\centering
\subcaption*{(c) Case 3}
\begin{tabular}{|c|c|c|}
\hline
12.3 & 0 & 0 \\
\hline
0 & 11.6 & 0 \\
\hline
0 & 0 & 9.9 \\
\hline
\end{tabular}
\end{minipage}
\end{tabular}
\end{table}

\begin{table}[h!]
\centering
\caption{Thermal conductivity values and temperature rise for different cases.}
\label{tab:thermal_cases}
\arrayrulecolor{red} 
\begin{tabular}{>{\centering\arraybackslash}m{1.2cm} 
                >{\centering\arraybackslash}m{1.5cm} 
                >{\centering\arraybackslash}m{1.5cm} 
                >{\centering\arraybackslash}m{2.5cm} 
                >{\centering\arraybackslash}m{2.5cm}}
\toprule
\textbf{Case} & \textbf{$k_z$} & \textbf{$k_r$} & $\boldsymbol{\Delta T_{\text{max}}}$ ($\omega = 300\,\mu$m) & $\boldsymbol{\Delta T_{\text{max}}}$ ($\omega = 180\,\mu$m) \\
\midrule
1 & 12.3 & 10.75 & 32.64 & 59.68 \\
\midrule
2 & 11.6 & 11.1  & 30.57 & 55.74 \\
\midrule
3 & 9.9  & 11.95 & 33.56 & 61.40 \\
\bottomrule
\end{tabular}
\end{table}

\section{Conclusion and Discussion}

\begin{table}[h]
\centering
\caption{Predicted laser performances with optimized parameters at $P_\text{abs}=45$ W. The percentage reduction was calculated relative to the reference value of 111.38 K simulated under similar condition used by Yao~\textit{et al.}}
\label{tab:conclusion}
\arrayrulecolor{red}
\begin{tabular}{>{\centering\arraybackslash}m{1cm} 
                >{\centering\arraybackslash}m{1.5cm}  
                >{\centering\arraybackslash}m{1.5cm}
                >{\centering\arraybackslash}m{1.5cm}
                >{\centering\arraybackslash}m{1.5cm}
                >{\centering\arraybackslash}m{1.5cm}
                >{\centering\arraybackslash}m{1.5cm}}
\toprule
$\omega$ ($\mu$m) & \multicolumn{2}{c}{Cylindrical rod} & \multicolumn{2}{c}{Square rod} & \multicolumn{2}{c}{Rectangular rod} \\ 
\cmidrule(lr){2-3} \cmidrule(lr){4-5} \cmidrule(lr){6-7}
 & $\Delta T_\text{max}$ (K) & \% reduction & $\Delta T_\text{max}$ (K) & \% reduction & $\Delta T_\text{max}$ (K) & \% reduction \\ 
\midrule
300 & 32.64 & 70.69 & 37.70 & 66.15 & 47.81 & 57.07 \\
260 & 39.59 & 64.45 & 45.46 & 59.18 & 55.38 & 50.27 \\
220 & 48.44 & 56.50 & 55.30 & 50.35 & 64.87 & 41.75 \\
186 & 57.82 & 48.08 & 65.76 & 40.95 & 74.60 & 33.02 \\
180 & 59.68 & 46.41 & 67.85 & 39.08 & 76.50 & 31.31 \\
\bottomrule
\end{tabular}
\end{table}

\begin{figure}[htp!]
 \centering
 \captionsetup{justification=justified}
\includegraphics[width=\linewidth]{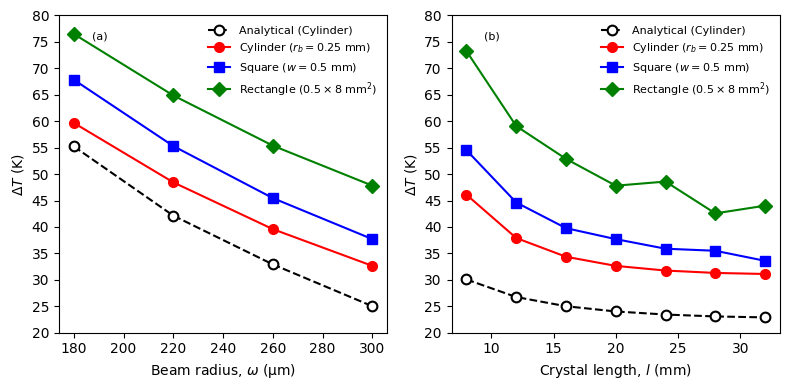}
\caption{(a) $\Delta T_{\text{max}}$ versus beam radius $\omega$ (fixed length $l=20$ mm) and (b) $\Delta T_{\text{max}}$ versus crystal length, $l$, for optimized thickness ($r_b$, $w$ and $w_1$) at $P_{\text{abs}} = 45$ W} 
\label{best}
\end{figure}

Table~\ref{tab:conclusion} summarizes the performance comparison of cylindrical, square, and rectangular laser rod geometries at $P_\text{abs} = 45$~W across varying beam radii ($\omega$). Figure~\ref{best}(a) shows the $\Delta T_{\text{max}}$ versus beam radius $\omega$ (fixed length $l = 20$~mm), while Fig.~\ref{best}(b) presents the variation of $\Delta T_{\text{max}}$ with crystal length $l$ for optimized cross-sectional dimensions ($r_b$, $w$, and $w_1$), along with analytical predictions for the cylindrical rod. The cylindrical geometry consistently demonstrates superior thermal performance, achieving significantly lower $\Delta T_\text{max}$ values than square or rectangular rods under identical conditions.

For a cylindrical rod ($r_b = 0.25$~mm) at $P_\text{abs} = 45$~W, $\Delta T_\text{max}$ decreases from 59.68~K at $\omega = 180$~$\mu$m to 32.64~K at $\omega = 300$~$\mu$m. In contrast, the square rod ($w = 0.5$~mm) yields higher values of 67.85~K and 37.70~K, while the rectangular rod ($0.5 \times 8$~mm$^2$) performs least optimally, reaching 76.50~K and 47.81~K for the same beam radii. Furthermore, Fig.~\ref{best}(b) highlights that increasing the crystal length effectively reduces $\Delta T_\text{max}$ across all geometries, emphasizing the importance of optimizing both transverse and longitudinal dimensions for effective thermal management.

These results notably surpass the experimental benchmarks set by Yao~\textit{et al.}, who reported $\Delta T_{\text{max}} = 111.38$ K at $P_{\text{abs}} = 25$ W (their saturation threshold). Our cylindrical configuration achieves:
\begin{itemize}
    \item A 70.2\% reduction (33.16 K) at 25 W
    \item A 48.08\% improvement (57.82 K at 45 W, $\omega = 186$ $\mu$m)
    \item A 70.7\% reduction (32.64 K at 45 W, $\omega = 300$ $\mu$m)
\end{itemize}

The analytical model for cylindrical rods predicts $\Delta T_{\text{max}}$ with a mean absolute error of 6.8 K compared to simulations results. This discrepancy arises because the analytical calculation assumes isotropic thermal conductivity ($k$), while the simulation accounts for the anisotropic heat conduction of the rod.
Future work will focus on experimental validation through proof-of-principle tests. 

\section*{Acknowledgements}
I would like to thank my supervisor, Prof. Yasuhara, for his guidance and support.

\bibliography{sn-bibliography}

\end{document}